\documentclass[10pt,conference]{IEEEtran}
\usepackage{booktabs}
\usepackage{multirow}
\usepackage{xurl}
\usepackage{amsmath,amssymb}
\usepackage{graphicx}
\usepackage{tabularx}
\usepackage{array}
\usepackage[most]{tcolorbox}
\usepackage{url}
\usepackage[hidelinks]{hyperref}

\newtcolorbox{rqanswer}{
    colback=gray!8,
    colframe=black!80,
    boxrule=0.5pt,
    arc=0pt,
    outer arc=0pt,
    left=5pt,
    right=5pt,
    top=3pt,
    bottom=3pt,
    before skip=3pt,
    after skip=3pt
}

\newcommand{\ansbox}[2]{\begin{rqanswer}\textbf{#1} #2\end{rqanswer}}
\usepackage{xcolor}

\renewcommand{\arraystretch}{0.94}
\begin{document}
\bstctlcite{BSTcontrol}
\title{Do Learned Correctness Evaluators Improve Cross-Generator Code
Selection?}
\author{
\IEEEauthorblockN{Salma Roshdy Aly}
\IEEEauthorblockA{\textit{University of Windsor}\\
Windsor, Ontario, Canada\\
\href{mailto:ali9o@uwindsor.ca}{ali9o@uwindsor.ca}\\
\href{https://orcid.org/0009-0000-5008-3308}{ORCID: 0009-0000-5008-3308}}
\and
\IEEEauthorblockN{Hussein Assaf}
\IEEEauthorblockA{\textit{University of Windsor}\\
Windsor, Ontario, Canada\\
\href{mailto:assafh@uwindsor.ca}{assafh@uwindsor.ca}\\
\href{https://orcid.org/0000-0003-4987-8423}{ORCID: 0000-0003-4987-8423}}
\and
\IEEEauthorblockN{Ziad Kobti}
\IEEEauthorblockA{\textit{University of Windsor}\\
Windsor, Ontario, Canada\\
\href{mailto:kobti@uwindsor.ca}{kobti@uwindsor.ca}\\
\href{https://orcid.org/0000-0001-9503-9730}{ORCID: 0000-0001-9503-9730}}
}
\maketitle

\begin{abstract}
Large language models (LLMs) can generate multiple solutions to the
same programming task, leaving users to choose among them. Approaches such as learned correctness evaluators predict
whether a program meets its specification using its source code,
execution results, or the generating model's internal representations. LLMs can also serve as judges when prompted
to assess program correctness. We investigate whether better
correctness prediction leads to better solution selection.

We evaluated six learned evaluators and 27 LLM judge configurations
on 6,843 Python programs generated by three LLMs for 2,281 tasks
across four benchmarks. In five-fold cross-validation, five evaluators
and 11 judge configurations exceeded the 66.0\% selection accuracy of a rule favoring
programs with no recorded crash. Choosing the generator with the
highest success rate on other tasks always selected the same LLM and
achieved 73.0\%. Combining both signals achieved 74.8\%, which none
of the methods exceeded. However, when we excluded the strongest generator
and compared solutions from two similarly sized
LLM generators, one LLM judge significantly outperformed
the combined rule on an external benchmark.

When scores from learned evaluators and LLM judges were used directly to select solutions, methods that better
distinguished correct from incorrect programs
generally selected correct solutions more often. When we
added scores to a predictor using information about which LLM generated
each program, which benchmark the task belonged
to, and whether the program crashed during
execution, discrimination improved in 45 of 47
fixed-test configurations and selection in only 12. On an external benchmark,
discrimination improved in 41 of 42 configurations and selection in
none. There, the three-generator baseline was already within 0.65
percentage points of the best attainable accuracy. Adding evaluator scores did not yield statistically
significant improvements in the selection of
correct solutions.

We recommend comparing evaluators with simple rules on the same
candidate pools and reporting how often they select a correct program.
 
\end{abstract}
\begin{IEEEkeywords}
LLM-generated code, program correctness, candidate selection, execution
traces, LLM judges, negative results
\end{IEEEkeywords}

\section{Introduction}
\label{sec:intro}

Three large language models (LLMs) each generate a
solution to the same programming task. If we can
keep only one, how should we choose?

In standard practice, we assess the correctness of generated programs by
running them against a test suite~\cite{passk}. However, available tests
may miss corner cases, and comprehensive test
suites may not always be available\cite{HumanEvalPlus}. Suppose one of the three programs
crashes while the other two produce different outputs for an input whose
expected output is unknown. We can rule out the program that crashed,
but how do we choose between the remaining two?

To address this problem, recent work has investigated \emph{learned
correctness evaluators}, models trained to predict whether a generated
program is correct. These evaluators use different sources of
information, including source code~\cite{Code-DiTing}, execution
feedback during training~\cite{RankEF}, internal representations of the
generating model~\cite{openia}, and program execution
results~\cite{LEVER}. Other approaches prompt LLMs to assess the
correctness of generated programs, a practice commonly referred to as
\emph{LLM judging}~\cite{codejudge,ice-score}.

By examining individual programs, these approaches may identify
incorrect implementations that execute without crashing. Indeed,
LEVER~\cite{LEVER} reports improvements over simply discarding programs
with execution errors. Ribeiro et
al.~\cite{On-LLMs-Internal-Representation} also show that internal model
representations can help rank programs generated by the same LLM.

When competing programs come from different LLMs, we can also consider
how often each LLM has produced correct solutions on other tasks. Spiess
et al.~\cite{Calibration-and-Correctness-LLM} compared raw model
confidence estimates with a simple predictor that assigned every program
the same probability of being correct, based on the observed proportion
of correct programs. The confidence estimates often performed worse
under the Brier score, which measures the mean squared error between
predicted probabilities and observed outcomes.

Assigning every program the same probability leaves all solutions
tied. We investigate whether estimating this proportion separately
for each LLM can help us choose among their solutions. We refer to each program
as a \emph{candidate} and the LLM that produced it as its
\emph{generator}. The fraction of a generator's programs that passed all
tests on other tasks is its \emph{generator success rate}.

Returning to our example, we could choose between the two programs with
no recorded crash by selecting the one whose generator has the higher
success rate. We call this strategy the \emph{combined rule}. It
requires neither source code analysis nor additional model inference.
Throughout this paper, \emph{execution status} indicates only whether a
crash was recorded. A program can finish without crashing and still fail
a test.

Although the combined rule favors candidates with
no recorded crash, it cannot determine whether
their behavior satisfies the specification.
Understanding program behavior through execution
is a well-established objective of dynamic analysis
in program comprehension~\cite{Systematic-Survey-of-Program-Comprehension}.
This raises a practical question: can examining
a candidate's code and execution behavior help us
select a correct candidate when we already know
its generator and execution status?

An evaluator may distinguish correct from incorrect candidates across
tasks yet struggle to rank candidates for the same task. Campos et
al.~\cite{Which-Signals-of-Code-Correctness-Survive-Distribution-Shift}
observed this distinction for execution-free predictors. We study \emph{cross-generator selection}, where each candidate comes
from a different generator. We ask whether gains over crash detection persist
when generator success rates are available and whether evaluator scores
complement these simple signals.

We address the following research questions.

\noindent\textbf{RQ1 -- How competitive are inexpensive
generator-aware and execution-status baselines against
learned correctness evaluators of LLM-generated code?}

\noindent\textbf{RQ2 -- How does the choice of evaluation
objective influence conclusions about correctness
evaluator effectiveness?}

\noindent\textbf{RQ3 -- To what extent do learned
correctness scores improve prediction and candidate
selection beyond generator identity, benchmark
identity, and execution status?}

To answer these questions, we study 6,843 candidates written in Python
by three open-weight generators (DeepSeek-R1-Distill-Qwen-32B (R1),
Meta-Llama-3-8B-Instruct (Llama), and Qwen2.5-Coder-7B-Instruct (Qwen)) for
2,281 tasks from HumanEval+\cite{HumanEvalPlus}, MBPP+\cite{HumanEvalPlus}, BigCodeBench\cite{BigCodeBench},
and LiveCodeBench\cite{livecodebench}. We evaluate six learned correctness
evaluators and 27 LLM judge configurations. We introduce ICT-Eval as
an experimental instrument to study whether intermediate program states
help predict correctness. ICT-Eval uses \emph{execution traces}, records
of these states used in program comprehension to understand
runtime behavior~\cite{Systematic-Survey-of-Program-Comprehension}.

We measure how well each method distinguishes correct from incorrect
candidates across tasks (\emph{discrimination}) and ranks and selects
candidates for the same task. Motivated by work combining confidence
estimates with other predictive
features~\cite{Multicalibration-for-LLM-based-Code-Generation}, we also
test whether adding evaluator scores to a statistical predictor
improves selection.

\ansbox{Negative Result.}{
In five-fold cross-validation, five of the six
learned evaluators and 11 of the 27 LLM judge
configurations outperform crash detection alone,
which achieves 66.0\% top-1 accuracy. The generator
success rate alone achieves 73.0\%, while the
combined rule achieves 74.8\%. None of the evaluated
methods in our study exceeds this accuracy.

However, the choice of generators matters. When
we exclude R1, the strongest generator, and select
between candidates from Qwen and Llama alone, one
LLM judge significantly outperforms the combined
rule on external benchmark, LiveCodeBench, by 1.15 percentage points.
}

\subsection{Hypotheses}
\label{sec:hypotheses}

A generator's success rate tells us how often it solved earlier tasks.
It cannot tell us when a less successful generator has produced the
only correct candidate. We expected learned evaluators to recognize
such cases by examining individual candidates and to improve selection
both independently and when combined with inexpensive predictors.

We preregistered the following three research
hypotheses before conducting our experiments. Each research hypothesis ($H_1$) is paired with its null hypothesis
($H_0$). The number of primes identifies the research question.

\noindent\textit{$H_0'$: Learned correctness evaluators
do not outperform inexpensive predictors in candidate
selection.}

\noindent\textit{$H_1'$: Learned correctness evaluators
outperform inexpensive predictors in candidate
selection.}

\noindent\textit{$H_0''$: Better correctness discrimination
does not translate into better candidate selection.}

\noindent\textit{$H_1''$: Better correctness discrimination
translates into better candidate selection.}

\noindent\textit{$H_0'''$: Incorporating learned correctness
scores into inexpensive predictors does not improve
candidate selection.}

\noindent\textit{$H_1'''$: Incorporating learned correctness
scores into inexpensive predictors improves candidate
selection.}

\paragraph{Artifact Availability}
The data and code for our statistical analyses are
publicly available.\footnote{%
\url{https://github.com/SalmaRoshdy-YG/Code-Selectors}}

\section{Correctness Assessment and Candidate Selection
--- Problem Specification}
\label{sec:problem}

A \emph{selector} scores each candidate and chooses the highest-scoring
one. Candidates tied for first have equal chances of selection. We
consider a candidate correct if it passed the full test suite.

In our example, the \emph{crash detector} scores the three candidates 0,
1, and 1. If only the second candidate is correct, the detector has a 50\%
chance of choosing it and receives half credit.

Suppose the second and third generators have success rates of 70\% and
50\%, respectively. The combined rule assigns scores of 0, .70, and .50.
It selects the second candidate and receives full credit. If only the
third had been correct, the same rule would have received no credit.

\subsection{Relationship Between Discrimination
and Selection}
Suppose a correct candidate for one task receives a score of .6 and an
incorrect candidate for another task receives .7. Increasing the scores of
all three candidates for the first task by .2 puts the correct candidate
ahead of the incorrect one. This improves discrimination for that pair
without changing which candidate the selector chooses for either
task~\cite{Which-Signals-of-Code-Correctness-Survive-Distribution-Shift}.

Even within a task, ranking and selection can lead to different
conclusions. \emph{Top-1 accuracy} measures how often the selected
candidate is correct. \emph{Pairwise accuracy} measures how often a
correct candidate outranks an incorrect one for the same task. If the
first and third candidates in a ranking are correct and the second is
incorrect, the selector receives full credit for its first choice. It
receives only half credit for ranking because only one of the two
correct candidates outranks the incorrect one.

We therefore assess discrimination, pairwise accuracy, and top-1
accuracy separately throughout the study.

\section{Methodology}
\label{sec:methodology}

For each task, we evaluate all selection methods
on the same three candidates, one from each
generator, to ensure a consistent comparison. Table~\ref{tab:instruments} summarizes the information
available to each method in our study.

\subsection{Benchmarks and Candidates}
\label{sec:populations}
We study 6,843 candidates across 2,281 Python tasks
(Table~\ref{tab:dataset}). DeepSeek-R1-Distill-Qwen-32B (R1),
Meta-Llama-3-8B-Instruct (Llama) and Qwen2.5-Coder-7B-Instruct (Qwen)
each generate one candidate per task. Thus we cannot assess ranking among
candidates from the same generator. Llama and Qwen use greedy decoding
(the most likely next token). R1 uses sampling with temperature 0.6,
top-$p$ 0.95 and eight-bit floating-point weights (FP8 for memory constraints). Generation
allows up to 32,768 new tokens within the context limit.

\begin{table}[t]
\centering\footnotesize
\caption{Tasks, candidates, correct candidates, recorded crashes and
generator success rates (\%) on the evaluation data. We estimate
selection scores on separate fitting tasks.}
\label{tab:dataset}
\setlength{\tabcolsep}{2.3pt}
\begin{tabular}{lrrrrrrr}\toprule
Benchmark & Tasks & Cand. & Correct & Crashes & R1 & Qwen & Llama\\\midrule
HumanEval+ &164&492&377&19&91.5&83.5&54.9\\
MBPP+ &374&1,122&766&116&81.0&67.4&56.4\\
BigCodeBench &1,132&3,396&1,313&777&46.4&39.1&30.5\\
LiveCodeBench &611&1,833&622&527&64.0&23.9&13.9\\\midrule
Total &2,281&6,843&3,078&1,439&--&--&--\\\bottomrule
\end{tabular}
\end{table}

\paragraph{Correctness labels and execution evidence}
We label a candidate as correct if it passes all
tests in its benchmark's test suite. To provide
execution-based methods with partial evidence
of candidate behavior, we expose the first half
of the available tests, rounded to the nearest
integer with a minimum of one. We refer to these
as \emph{exposed tests} and record the fraction
that each candidate passes. For LiveCodeBench (our external benchmark), public tests precede private
tests in the test suite. Consequently, the exposed
tests include private inputs for 601 of the 611
tasks. Although we limit the exposure pool to
100 tests, this limit has no effect because the
largest suite contains 52 tests.

We also use the exposed tests to determine each
candidate's execution status. The \emph{crash detector} checks
individual calls in HumanEval+ and MBPP+ and selected test methods
in BigCodeBench for execution failures. On LiveCodeBench, it checks
for abnormal exits and timeouts. A candidate that produces
an incorrect output without crashing retains a
non-crashing status.

\paragraph{Evaluation sets}
We split the data by task, keeping all three
candidates together to prevent overlap between
fitting and evaluation tasks.

\emph{Five-fold cross-validation (CV).}
For RQ1, we divide the 1,670 tasks from HumanEval+,
MBPP+, and BigCodeBench (the in-distribution
benchmarks) into five folds. We fit the predictors
on four folds and evaluate them on the remaining
fold. Repeating this process for each fold yields
out-of-fold (OOF) scores for all 5,010 candidates.

\emph{Fixed test set.}
To assess the additional value of evaluator scores,
we use a separate validation set to learn how to
combine them with inexpensive predictors. We split
the same 1,670 tasks into training, validation,
and test sets of 1,335, 166, and 169 tasks
(4,005, 498, and 507 candidates), respectively.
We evaluate the combinations on the 169 test tasks,
which also appear in the OOF analysis.

\emph{External benchmark.}
To examine whether predictors fitted on the three
in-distribution benchmarks generalize to another
benchmark, we evaluate them on 611 additional tasks
from LiveCodeBench (LCB). We exclude LCB labels
from fitting.

Finally, to examine whether selectors can distinguish
candidates that pass simple execution checks, we
first restrict selection to candidates with no
recorded crash (NC). We then require that they also
pass all exposed tests (EP), yielding the NC+EP
subset. We use the original scores without refitting.

\subsection{How We Score the Candidates}
\label{sec:evaluators}
\subsubsection{Inexpensive baselines}
The crash detector assigns zero to candidates with a recorded crash and
one to all others. Following Spiess et
al.~\cite{Calibration-and-Correctness-LLM}, we also use observed
correctness rates. We calculate the fraction of candidates passing all
tests in the fitting set overall, by generator, by benchmark, and by
generator within each benchmark.

The combined rule assigns zero to candidates with a recorded crash and the
generator success rate to the rest. It requires execution records but no
benchmark identity. We call these strategies inexpensive because scoring
requires no additional neural inference.

To measure the contribution of execution status, we fit two logistic
regression models. $M_2$ estimates the probability of passing from
generator and benchmark identity. $M_3$ adds execution status.
Benchmark identity allows predicted probabilities to vary across benchmarks.
Within a fitted model, the benchmark adjustment is the same for all
candidates for a task, so it cannot directly change their order.
Omitting it during fitting could change other weights.

\subsubsection{Learning from execution traces with ICT-Eval}
Among the existing learned correctness evaluators we compare
(Table~\ref{tab:instruments}), only LEVER~\cite{LEVER} uses
execution results when scoring a candidate. Its verifier
receives the observed outputs or errors but does not follow
how variable values change during execution.

\begin{figure*}[t]
\centering\includegraphics[width=.96\textwidth]{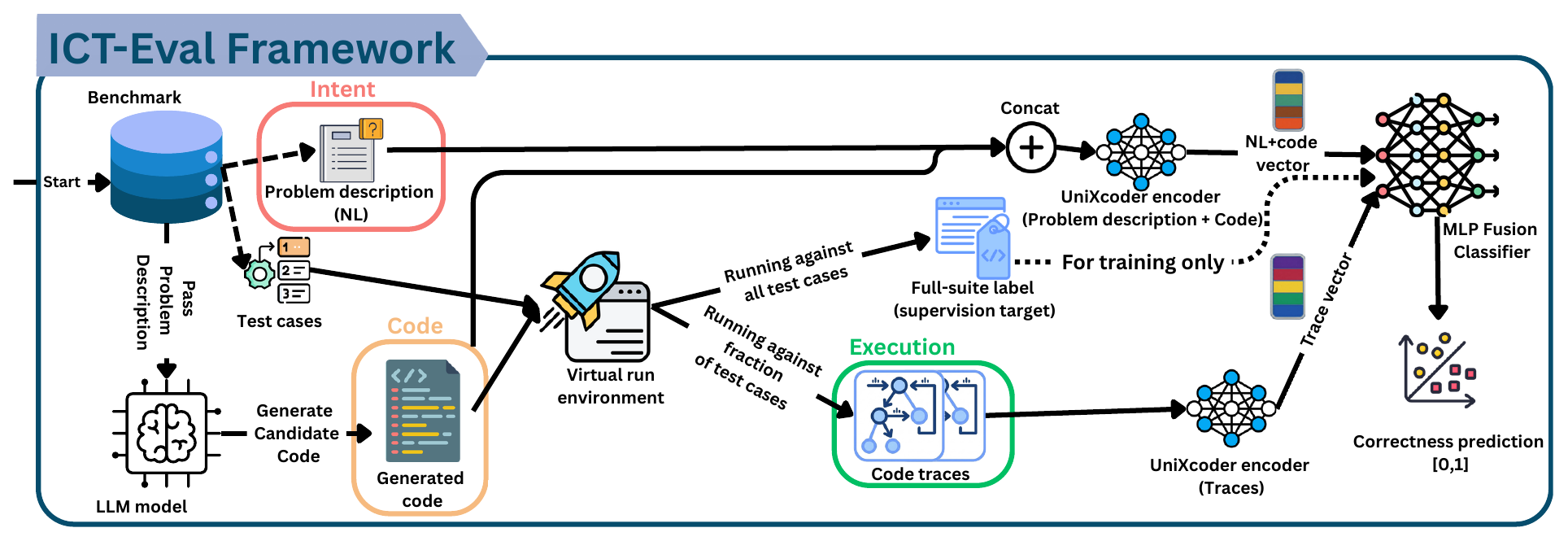}
\caption{ICT-Eval architecture. Separate encoders process static information and execution evidence; full-suite labels supervise training only.}
\label{fig:icteval_architecture}
\end{figure*}

We therefore introduce ICT-Eval as an experimental instrument
to examine whether a learned evaluator that uses execution
traces can help predict program correctness and select a
correct candidate. As Figure~\ref{fig:icteval_architecture}
shows, ICT-Eval uses two independently fine-tuned UniXcoder-base
encoders \cite{UniXcoder}. One processes the problem specification (\underline{i}ntent) and candidate
code \underline{c}ode). The other processes test inputs, observed outputs, and
the sequence of intermediate program states recorded in the
trace (\underline{t}trace). A linear layer followed by LayerNorm and ReLU reduces each
768-dimensional representation to 128 dimensions. A classifier with
layer sizes 256--512--512--1, ReLU activations, and dropout of 0.3
combines the two representations and returns a sigmoid score between
zero and one.

\paragraph{Training and variants}
Table~\ref{tab:icteval_training} summarizes the three training runs. To
address class imbalance, we use weighted binary cross-entropy with
positive weight $\min(n_{\mathrm{neg}}/n_{\mathrm{pos}},6)$, the ratio
of incorrect to correct training candidates capped at six. We select the
checkpoint with the highest rank agreement (Kendall's $\tau$) on each
fold's validation tasks. We use the same architecture across all folds.
\begin{table}[t]
\centering\small
\caption{ICT-Eval training settings.}
\label{tab:icteval_training}
\begin{tabular}{ll}\toprule
Parameter & Setting\\\midrule
Optimizer / weight decay & AdamW / 0.01\\
Encoder / head learning rate & $2\times10^{-5}$ / $10^{-4}$\\
Batch size / maximum epochs & 32 / 30\\
Early-stopping patience & 5 epochs\\
Validation metric & Kendall's $\tau$\\
Random seeds & 42, 43, 44\\\bottomrule
\end{tabular}
\end{table}

We compare three ICT-Eval variants. Standard
ICT-Eval uses execution traces, which can be
truncated before all exposed tests are represented.
To examine whether broader test coverage improves
performance, \emph{AllExposed} summarizes the
inputs, outputs, and intermediate states of every
exposed test. \emph{No-trace} uses only the
specification and candidate code. We
train it separately with one encoder, so differences from ICT-Eval may
reflect both the available information and model capacity.

We limit the specification and code to 512 tokens. We retain up to
300 events per trace and truncate the joined traces to 1,536 characters
before applying the encoder's 512-token limit. The AllExposed summaries use up to 510 tokens for the fixed
split and CV seed 42, and 384 tokens for CV seeds 43--44. We chose the architecture and input limits
heuristically to accommodate both static and
execution information within the available
computational resources. Since ICT-Eval serves
as an experimental instrument, we do not aim
to establish an optimal architecture.

\subsubsection{Other evaluators and judges}
We selected four additional approaches because they differ in the
information they use during training and when scoring a new candidate
(Table~\ref{tab:instruments}). OPENIA~\cite{openia} uses hidden states,
the numerical representations a generator computes internally.
RankEF~\cite{RankEF} (CodeT5+, 770 million parameters) learns from
execution feedback during training but needs only the specification and
code to score a new candidate. LEVER~\cite{LEVER} (T5-large) also observes execution results and errors at scoring time. To obtain a score for each candidate, we use its
verifier directly, omitting generation-probability weighting and pooling
across candidates with identical execution results.
Code-DiTing~\cite{Code-DiTing} reasons about correctness from the
specification and code. We draw seven samples at temperature 0.6 from
each of its two released checkpoints, with 1.5 and 7 billion parameters.
Counting these checkpoints separately gives six learned evaluators
including ICT-Eval. We use existing implementations where possible and adapt LEVER, RankEF
and Code-DiTing to our common scoring task. Our comparisons apply to
these scoring implementations. 

\begin{table}[t]
\centering\footnotesize
\caption{Information available to the evaluation instruments at inference.}
\label{tab:instruments}
\setlength{\tabcolsep}{4pt}
\begin{tabularx}{\columnwidth}{l>{\raggedright\arraybackslash}X}\toprule
Instrument & Information \\\midrule
ICT-Eval / AllExposed & Specification, code, execution evidence\\
No-trace & Specification, code\\
LEVER (verifier) & Specification, code, observed results/errors\\
RankEF & Specification, code\\
OPENIA & Generator hidden states\\
Code-DiTing & Specification, code\\
LLM judges & Specification, code; optional inputs or traces\\
Crash detector & Execution status\\
Generator success rate & Generator identity\\
Combined rule & Generator identity and execution status\\
Other success rates & Overall, by benchmark, or by generator within each benchmark\\
Logistic $M_2$ & Generator and benchmark identity\\
Logistic $M_3$ & Generator and benchmark identity,
execution status\\
Logistic $G$ & Generator identity\\
Pairwise logistic $P_1$ & Generator identity\\
Pairwise logistic $P_2$ & Generator identity
and execution status\\
\bottomrule
\end{tabularx}
\end{table}
We also evaluate three strategies for prompting LLMs to judge
correctness without providing worked examples (zero-shot judging).
Vanilla asks for a direct verdict. CodeJudge asks for an analysis
followed by a verdict. ICE-Score asks for an ordinal rating, which we
rescale to $[0,1]$. We use each strategy with R1-Distill-Qwen-32B,
Qwen2.5-Coder-7B, and Llama-3-8B.

To examine how additional information affects each judge, we first
provide only the specification and code (static). We then evaluate two
further conditions, one with exposed test inputs (+ inputs) and one with
execution traces (+ trace). Combining three models, three strategies,
and three conditions gives 27 configurations
(Table~\ref{tab:rq1_performance}). We withhold expected outputs in all
conditions. If we cannot extract a score from a response, we assign 0.5.

\subsection{Experiments and Configurations}
\label{sec:design}
\paragraph{RQ1: Standalone evaluation}
We estimate success rates and fit logistic baselines on four folds and
evaluate on the fifth. We also report results by benchmark, including
LCB. The combined rule uses generator success rates
and execution status, neither of which is explicitly
provided to the judges. Similarly, Spiess et
al.~\cite{Calibration-and-Correctness-LLM} compare
model-derived confidence estimates against observed
correctness rates. We therefore compare strategies
using their respective inputs and cannot determine
how judges would perform with the same information
as the combined rule.

\paragraph{RQ2: Evaluation objectives}
We next examine whether the choice of metric changes which methods
appear most effective. We rank the six learned evaluators and 27 LLM
judge configurations separately by each metric. We repeat this
comparison for \emph{augmented models}, each of which adds one evaluator
score to $M_3$. We measure agreement between rankings using Spearman's
rank correlation ($\rho$). A value of $+1$ indicates identical rankings,
$-1$ indicates reversed rankings, and values near zero indicate little
agreement.

\paragraph{Evaluator configurations}

For the exploratory RQ2 and RQ3 comparisons,
we restrict our analysis to the evaluator
families and judging strategies examined in RQ1.
Each configuration must provide scores for both
the fitting and evaluation sets to support the
same comparison.

Both sets include 27 judge configurations, two Code-DiTing sizes,
and nine ICT-Eval scores (three variants with three seeds each).
Three runs each of LEVER, OPENIA, and RankEF bring the fixed-test
total to 47. For LCB, OPENIA, RankEF, and two versions of LEVER
(with and without execution results) bring the total to 42. Because several configurations use the same
underlying models and evaluate the same candidates,
their results may be correlated.

\paragraph{RQ3: Incremental predictive value}
We compare $M_3$ alone with $M_3$ plus one evaluator score. For LLM judges, we incorporate the scores obtained
from the original prompts into $M_3$, allowing us
to assess whether their judgments provide additional
predictive information beyond the baseline features.
We also jointly incorporate ICT-Eval and No-trace
scores to examine whether their predictions provide
complementary information.

We clip each score $s$ to $[10^{-6},1-10^{-6}]$ before converting it to
log odds $\log(s/(1-s))$ to avoid infinite values. Logistic regression
fits a weight for this feature alongside the baseline features. Each
generator and benchmark seen during fitting has a binary indicator. Since LiveCodeBench is excluded from fitting,
it has no corresponding benchmark coefficient.
We therefore set all benchmark indicators to zero
when evaluating its candidates. We use an intercept, $L_2$
regularization ($C=1$), at most 1,000 iterations and tolerance
$10^{-9}$. We exclude expected outputs, exposed-test pass fractions and
correctness labels as features.

\begin{table}[!t]
\centering
\small
\caption{OOF performance on 5,010 candidates from 1,670 tasks.
Benchmarks have equal weight. ICT-Eval rows average three seed
metrics. Indented variants supplement the 33 standalone methods.
Bold marks the best score per metric among the selectors.}
\label{tab:rq1_performance}
\setlength{\tabcolsep}{3pt}
\renewcommand{\arraystretch}{1.02}

\begin{tabular}{lccc}
\toprule
\textbf{Method} &
\textbf{AUROC} &
\textbf{Pairwise} &
\textbf{Top-1} \\
\midrule

\multicolumn{4}{l}{\textit{Inexpensive baselines}} \\

Overall success rate
    & .495 & .500 & .612 \\
Benchmark success rate
    & .446 & .500 & .612 \\
Generator success rate
    & .641 & .812 & .730 \\
{\footnotesize Generator success rate by benchmark}
    & .623 & .812 & .730 \\
Crash detector
    & .644 & .651 & .660 \\
Combined rule
    & .740 & \textbf{.868} & \textbf{.748} \\
Logistic $M_2$ (no execution status)
    & .626 & .812 & .730 \\
Logistic $M_3$ (with execution status)
    & .728 & \textbf{.868} & \textbf{.748} \\

\midrule
\multicolumn{4}{l}{\textit{Learned evaluators}} \\

ICT-Eval
    & .673 & .650 & .661 \\
\quad No-trace & .578 & .521 & .614 \\
\quad AllExposed & .682 & .676 & .668 \\
LEVER (verifier)
    & .719 & .689 & .679 \\
OPENIA
    & .740 & .772 & .711 \\
RankEF
    & .583 & .470 & .595 \\
Code-DiTing 1.5B
    & .754 & .723 & .691 \\
Code-DiTing 7B
    & \textbf{.796} & .781 & .706 \\

\midrule
\multicolumn{4}{l}{
    \textit{DeepSeek-R1-Distill-Qwen-32B}} \\

Vanilla (static)
    & .758 & .791 & .714 \\
Vanilla (+ inputs)
    & .772 & .795 & .720 \\
Vanilla (+ trace)
    & .788 & .825 & .729 \\

CodeJudge (static)
    & .740 & .770 & .706 \\
CodeJudge (+ inputs)
    & .748 & .770 & .710 \\
CodeJudge (+ trace)
    & .795 & .833 & .730 \\

ICE-Score (static)
    & .719 & .757 & .702 \\
ICE-Score (+ inputs)
    & .737 & .768 & .708 \\
ICE-Score (+ trace)
    & .768 & .788 & .719 \\

\midrule
\multicolumn{4}{l}{
    \textit{Meta-Llama-3-8B-Instruct}} \\

Vanilla (static)
    & .534 & .517 & .615 \\
Vanilla (+ inputs)
    & .541 & .524 & .617 \\
Vanilla (+ trace)
    & .650 & .613 & .647 \\

CodeJudge (static)
    & .555 & .520 & .616 \\
CodeJudge (+ inputs)
    & .567 & .535 & .624 \\
CodeJudge (+ trace)
    & .644 & .595 & .645 \\

ICE-Score (static)
    & .574 & .529 & .620 \\
ICE-Score (+ inputs)
    & .586 & .540 & .623 \\
ICE-Score (+ trace)
    & .640 & .583 & .639 \\

\midrule
\multicolumn{4}{l}{
    \textit{Qwen2.5-Coder-7B-Instruct}} \\

Vanilla (static)
    & .556 & .563 & .629 \\
Vanilla (+ inputs)
    & .564 & .562 & .629 \\
Vanilla (+ trace)
    & .634 & .636 & .655 \\

CodeJudge (static)
    & .618 & .597 & .642 \\
CodeJudge (+ inputs)
    & .621 & .602 & .645 \\
CodeJudge (+ trace)
    & .703 & .688 & .674 \\

ICE-Score (static)
    & .611 & .587 & .637 \\
ICE-Score (+ inputs)
    & .668 & .615 & .649 \\
ICE-Score (+ trace)
    & .735 & .711 & .683 \\

\midrule
Oracle (selection ceiling) & -- & -- & .803 \\
\bottomrule
\end{tabular}
\end{table}

For each comparison, we fit the baseline and its augmented version on
the same tasks. For the fixed test set, we fit both models on the 498
validation candidates and evaluate them on the 507 test candidates. For LCB,
we fit both models using the 5,010 in-distribution candidates and their
OOF predictions. For ICT-Eval, we evaluate each seed separately and also
use the mean of the three predicted probabilities for each candidate
(\emph{ensemble score}).

We also repeat the comparison using $M_2$ and the ICT-Eval ensemble.
This check removes execution status from the baseline and retains all
candidates, including those with recorded crashes. For the OOF analysis, we use a fixed rule to
combine evaluator scores with $M_3$ to avoid
potential data leakage across folds. Scores above
0.5 increase the baseline prediction, whereas
scores below 0.5 decrease it. The exact calculation
is provided in our replication package.

\paragraph{Exploratory comparisons}
We repeat selection for each pair of generators, keeping the original
scores. To examine whether judges favor their own generator, we compare
its score with the mean for other candidates with the same correctness
label on the same task. We subtract the mean of the corresponding
differences from the two other judges using the same strategy and
evidence. This controls for differences shared across judges.

Three logistic baselines omit benchmark identity. Using generator
identity alone, $G$ predicts correctness and $P_1$ ranks candidates
within each task. The pairwise model $P_2$ adds execution status to
$P_1$. Each model is fitted with and without each score on the
same partitions as $M_3$. The pairwise models learn from feature
differences between correct and incorrect candidates, using both
orders, no intercept and equal total weight per mixed-label task.
The fixed-test fit uses 66 such validation tasks (132 pairs) and the
external fit uses 656 (1,312 pairs). We rank all evaluation candidates
by their linear scores.
\subsection{Formal Analysis}
\label{sec:metrics}
\paragraph{Discrimination and selection}
We compare each correct candidate with each incorrect one, awarding one
point if the correct candidate scores higher, half for a tie and zero
otherwise. The area under the receiver operating characteristic curve
(AUROC) averages these points over all such pairs within a benchmark.
Pairwise accuracy first averages them within each task, then across
\emph{mixed-label tasks}, those with both correct and incorrect
candidates.

Top-1 accuracy averages the fraction of correct candidates among those
tied for first over all tasks. The \emph{oracle} always selects a
correct candidate when one exists, giving the maximum attainable top-1
accuracy. Task-level Somers' $D$ measures agreement between task
rankings by mean score and proportion of correct candidates.

We compute metrics separately for each benchmark and weight the three
in-distribution benchmarks equally so the largest cannot dominate. We
report LCB separately.
\paragraph{Statistical comparisons}
We draw 10,000 paired bootstrap samples of tasks with replacement
within each benchmark, keeping each task's candidates together.
We report unadjusted 95\% percentile confidence intervals (CIs).
RQ1 uses paired differences and RQ2 uses Spearman's
$\rho$ to assess whether higher AUROC accompanies better ranking
and selection.

For RQ3 we apply Holm's correction separately to the six primary
tests per evaluation set (three ICT-Eval seeds crossed with AUROC and
pairwise accuracy). A sensitivity check adds top-1 accuracy to this
family. For the original exploratory comparisons, including top-1,
we apply Benjamini--Hochberg (BH) correction within evaluation set,
candidate subset, benchmark or aggregate, and metric.

For the additional sensitivity analyses we apply BH separately within
each evaluation set to the families of generator-pool contrasts,
augmentation contrasts, judge comparisons and ICT-Eval variants.
Each family includes all its aggregate outcomes. We use two-sided
bootstrap tests and report adjusted $p$-values below .05 as significant.

\section{Results}
\label{sec:results}

\subsection{RQ1: Competitiveness of Inexpensive Baselines}
\label{sec:rq1}
Table~\ref{tab:rq1_performance} compares methods on 5,010 OOF candidates
from 1,670 tasks, weighting the three benchmarks equally. We compute
differences before rounding. A difference of .01 in top-1 accuracy
represents one percentage point.

\paragraph{Crash detection alone}
When all candidates receive the same score, each has an equal chance of
selection. Both the overall and benchmark success rates produce such
ties and achieve .612 top-1 accuracy. Their AUROC can differ from .500
because the estimated rates vary across folds. Favoring candidates with
no recorded crash raises top-1 accuracy to .660. Five of the six learned
evaluators and 11 of the 27 LLM judge configurations exceed this
accuracy.

\paragraph{Selection without executing the candidates}
Using generator success rates alone selected R1 on every OOF task.
This rule achieved .812 pairwise and .730 top-1 accuracy, matching
the strongest judge in top-1 accuracy to three decimals. Of 692 tasks
where R1 failed, 161 had a correct alternative. The combined rule
recovered 37 of these without losing a correct R1 selection. The oracle
achieved .803 top-1 accuracy.

ICT-Eval improves AUROC over the generator success
rate by .032 (95\% paired CI $[.001,.062]$), but its pairwise and top-1
accuracies are lower by .162 and .068 (CIs $[-.203,-.121]$ and
$[-.089,-.049]$).

\paragraph{The combined rule}
The combined rule achieves .740 AUROC, .868
pairwise accuracy and .748 top-1 accuracy. No standalone evaluator or
judge exceeds either selection score. A logistic regression using
generator identity, benchmark identity and execution status ($M_3$)
reaches the same rounded selection scores. Adding execution status to
$M_2$ raises AUROC from .626 to .728. Relative to the generator success
rate, $M_3$ gains .087 in AUROC, .056 in pairwise accuracy and .019 in
top-1 accuracy (CIs $[.072,.103]$, $[.040,.074]$ and $[.011,.027]$).

\paragraph{Discrimination and selection}
Code-DiTing 7B and trace-conditioned CodeJudge
with R1 both exceed the combined rule
in AUROC by approximately .055.
However, their top-1 accuracies are lower by .042
and .018, respectively (95\% paired CIs
$[-.057,-.028]$ and $[-.028,-.008]$).
Both also achieve lower pairwise accuracy.

\paragraph{LLM judges}
Across the nine combinations of three judge models and three strategies,
adding test inputs alone generally produces small changes. Providing
traces raises all three point estimates relative to static judging in
every combination. Based on the rounded values in
Table~\ref{tab:rq1_performance}, the increases range from .030 to .124
for AUROC, .031 to .124 for pairwise accuracy and .015 to .046 for top-1
accuracy. Trace-conditioned CodeJudge with R1 has the highest judge
scores on all three metrics (.795, .833 and .730).

\begin{figure*}[t]
\centering\includegraphics[width=\textwidth]{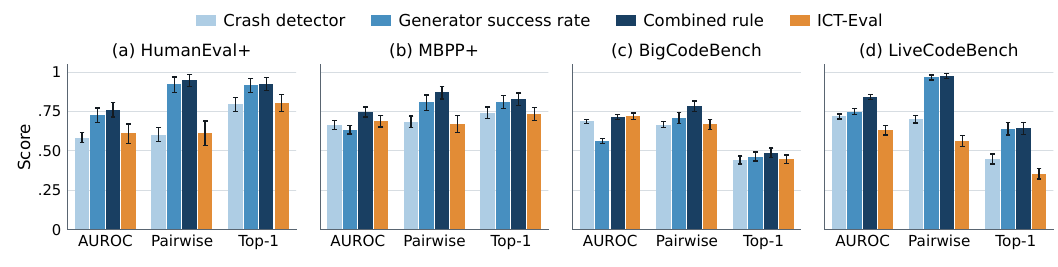}
\caption{Benchmark-specific performance of three inexpensive rules and ICT-Eval. Panels (a)--(c) use out-of-fold predictions. Panel (d) shows results on LiveCodeBench, an external benchmark. The combined rule uses the generator success rate for candidates with no recorded crash and zero otherwise. Pairwise and Top-1 denote accuracies. Whiskers show 95\% task-bootstrap confidence intervals.}
\label{fig:rq1_benchmarks}
\end{figure*}
\paragraph{Benchmark variation}
Of the four methods in Figure~\ref{fig:rq1_benchmarks}, the combined
rule has the highest observed top-1 accuracy on each benchmark. The gain
over the generator success rate alone ranges from .002 on LiveCodeBench
to .025 on BigCodeBench. On BigCodeBench, ICT-Eval and the crash
detector alone achieve similar top-1 accuracy (.446 and .442).

The comparison with the logistic baseline $M_3$ also illustrates how the
choice of metric matters. On BigCodeBench, ICT-Eval slightly exceeds
$M_3$ in AUROC (.720 vs.\ .715) but falls below it in pairwise accuracy
(.668 vs.\ .783). On LCB, Code-DiTing 7B exceeds $M_3$ in AUROC (.906
vs.\ .843) but falls below it in pairwise accuracy (.864 vs.\ .976) and
top-1 accuracy (.557 vs.\ .642).
\paragraph{Selection after filtering} Among candidates with no recorded
crash (NC, 4,098 candidates), $M_3$ achieves .804 pairwise and .769
top-1 accuracy; trace-conditioned CodeJudge with R1 achieves .802 and
.764, and Code-DiTing 7B achieves .794 and .757. When we also require
passing every exposed test (NC+EP, 2,858 candidates), the corresponding
$M_3$ scores are .386 and .909, compared with .686 and .910 for
ICT-Eval. Thus, the full-population selection disadvantage does not hold
uniformly after filtering. Only 135 mixed-label tasks remain in NC+EP (3
HumanEval+, 4 MBPP+, 128 BigCodeBench), so just three or four tasks
determine the pairwise result for each of two equally weighted
benchmarks.

\paragraph{Changing the generator pool}
Across all three combinations of two-generator pools, none of the 33 methods exceeded
the combined rule in OOF top-1 accuracy. On the fixed test set, five
exceeded it for R1 and Qwen, with no significant gain after correction.
On LCB, six exceeded it for Qwen and Llama. Of these six, only the trace-conditioned
R1 Vanilla judge improved significantly after correction
($+.011$, 95\% CI $[.002,.023]$, BH-adjusted $p=.045$). Its corresponding
differences were $-.007$ OOF and $-.016$ on the fixed test set.

\paragraph{Variants and judge scores}
AllExposed improved top-1 accuracy over ICT-Eval by .007
(CI $[-.008,.022]$). No-trace scored lower on all three metrics.
For incorrect candidates, the score difference favoring the judge's
own generator relative to the other judges was positive in all 27 OOF
configurations (median .168 on a 0--1 scale). It remained significant
in 26 after BH correction. This association may reflect differences in
style, score scales or response parsing \cite{Biases-in-llm-judges-for-code-Evaluation}.
\begin{rqanswer}
\textbf{Answer to RQ1:} Several learned evaluators and LLM judges in our experiments
outperform crash detection alone in top-1 accuracy. Across the full
OOF population, none exceeds the combined rule or $M_3$ in pairwise
or top-1 accuracy. These results do not support $H_1'$ when both
generator success rates and execution status are available.
\end{rqanswer}

\subsection{RQ2: How the Metric Changes the Ranking of Evaluators}

\label{sec:rq2}
Code-DiTing 7B achieved higher AUROC than the combined rule but
selected a correct candidate less often. To examine whether this pattern
extends to other evaluators, we ranked the 33
standalone methods listed in
Table~\ref{tab:rq1_performance} using their
separate fixed-test and LCB scores. AUROC and top-1 rankings agreed closely on both sets
($\rho=.849$ and $.953$, respectively).

\begin{figure}[t]
\centering\includegraphics[width=\columnwidth]{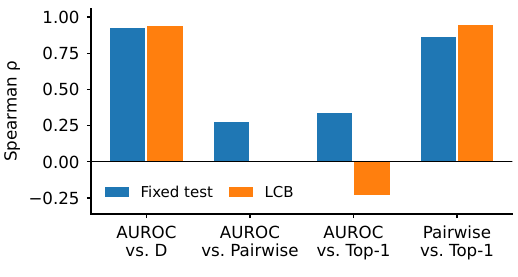}
\caption{Agreement between rankings of augmented models ($M_3$ plus one evaluator score). Pairwise and Top-1 denote accuracies. $D$ denotes task-level Somers' $D$. Correlations describe related configurations.}
\label{fig:rq2_agreement}
\end{figure}

Figure~\ref{fig:rq2_agreement} shows a different pattern when we compare
models that add a score to $M_3$. Across 47 fixed-test and 42 LCB
configurations, the correlations between AUROC and top-1 accuracy are
.339 and $-.226$, respectively. Agreement between AUROC and pairwise
accuracy is also weak ($.276$ and $.008$). Pairwise and top-1 accuracy
agree more closely ($.860$ and $.942$). AUROC agrees most closely with
task-level Somers' $D$ ($.926$ and $.939$), which assesses how well mean
scores order tasks by their proportion of correct candidates.

\begin{rqanswer}
\textbf{Answer to RQ2:}
Among standalone evaluators and judges, higher AUROC generally
accompanies higher top-1 accuracy, consistent with $H_1''$. Among
augmented models, this association is weak on the fixed test set
and negative on LCB.
\end{rqanswer}

\subsection{RQ3: Incremental Predictive Value}
\label{sec:rq3}
RQ2 compares augmented models with one another. To determine whether
adding a score helps, we now compare each augmented model with $M_3$
alone. AUROC rises in 45 of 47 augmented models on the fixed test set
and 41 of 42 on LCB. Top-1 accuracy rises in just 12 of 47 and 0 of 42,
respectively. These counts include both statistically significant
and nonsignificant changes.

\begin{table*}[t]
\centering\small
\caption{Adding ICT-Eval. Each change ($\Delta$)
is the metric for the augmented model minus the
same metric for $M_3$. Brackets give 95\%
task-bootstrap confidence intervals. Asterisks
indicate statistically significant AUROC gains
for individual seeds after Holm correction.}
\label{tab:rq3_ict}
\setlength{\tabcolsep}{5pt}
\begin{tabular}{llccc}\toprule
Population & Configuration & $\Delta$ AUROC & $\Delta$ Pairwise accuracy & $\Delta$ Top-1 accuracy\\\midrule
Fixed test & Seed 42 & $.019\ [-.008,.048]$ & $.000\ [.000,.000]$ & $.000\ [.000,.000]$\\
 & Seed 43 & $.021\ [-.006,.051]$ & $.000\ [.000,.000]$ & $.000\ [.000,.000]$\\
 & Seed 44 & $.054^{*}\ [.018,.092]$ & $-.017\ [-.041,.000]$ & $.000\ [.000,.000]$\\
 & Ensemble & $.043\ [.013,.077]$ & $-.003\ [-.011,.000]$ & $.000\ [.000,.000]$\\\midrule
LCB & Seed 42 & $.009\ [.001,.017]$ & $-.005\ [-.011,.000]$ & $-.005\ [-.011,.000]$\\
 & Seed 43 & $.014^{*}\ [.005,.022]$ & $-.002\ [-.005,.000]$ & $-.002\ [-.005,.000]$\\
 & Seed 44 & $.018^{*}\ [.008,.028]$ & $-.005\ [-.011,.000]$ & $-.005\ [-.011,.000]$\\
 & Ensemble & $.016\ [.008,.025]$ & $-.002\ [-.005,.000]$ & $-.002\ [-.005,.000]$\\\bottomrule
\end{tabular}
\end{table*}
\paragraph{Adding ICT-Eval to the baseline} Table~\ref{tab:rq3_ict}
shows what changes when we add ICT-Eval scores to $M_3$. On the fixed
test set, $M_3$ achieves an AUROC of .742, pairwise accuracy of .851 and
top-1 accuracy of .741. Only the AUROC gain for seed 44 remains
significant after Holm correction ($p=.019$ adjusted). On LCB, the
corresponding baseline scores are .843, .976 and .642. The AUROC gains
for seeds 43 and 44 remain significant after correction ($p=.009$ and
$.0024$). Including top-1 in the nine-test Holm correction retained
the same three AUROC gains and no significant selection gains.

For seeds 42, 43 and 44, adding ICT-Eval changed the top-ranked set
on five, four and four of the 169 fixed-test tasks, respectively.
Every change preserved expected correctness, giving top-1 difference
intervals of $[0,0]$. On LCB, the corresponding counts were five, two
and five. One to three changes per seed reduced expected correctness
and none improved it.
\begin{figure*}[t]
\centering\includegraphics[width=\textwidth]{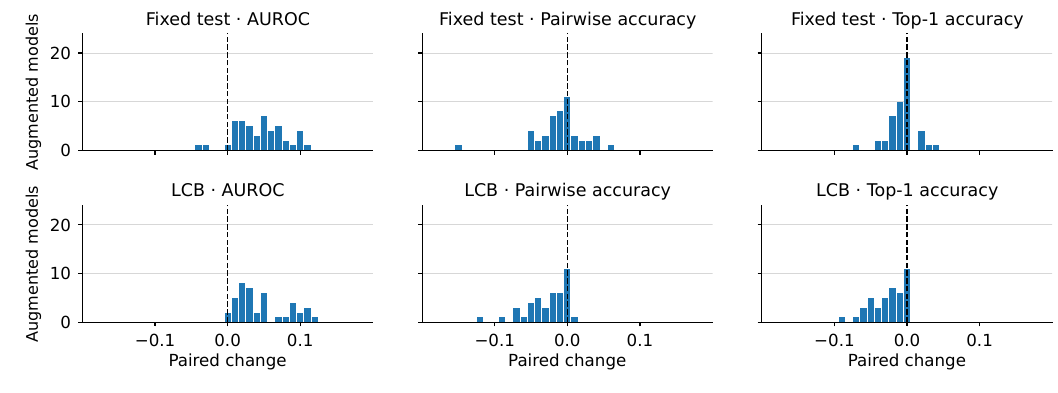}
\caption{Changes in each metric after adding a learned score to $M_3$ for 47 augmented models on the fixed test set and 42 on LCB. Each bar counts models in an interval of width .01. Bars to the right of the dashed zero line show gains and those to the left show losses. The central bar includes small changes in both directions. The augmented models share evaluators and candidate pools.}
\label{fig:rq3_histograms}
\end{figure*}
\paragraph{Across evaluators}
Pairwise accuracy increases for 14 of 47 augmented models on the fixed
test set and 2 of 42 on LCB (Figure~\ref{fig:rq3_histograms}). After applying Holm's correction to the primary comparisons and
recalculating the Benjamini--Hochberg correction for the exploratory
comparisons, 17 AUROC gains on the fixed test set and 39 on LCB
remain significant. No increase in top-1 accuracy remains significant
in either set. Top-1 accuracy decreases significantly for
one augmented model on the fixed test set and 29 on LCB.

On LCB, $M_3$ already achieves .976 pairwise accuracy. This measure
considers only tasks with both correct and incorrect candidates. Top-1
accuracy also includes tasks on which all three candidates are correct
or all three are incorrect. No change in selection can affect the
outcome on those tasks. Consequently, even a selector that always
chooses a correct candidate when one is available could raise top-1
accuracy on LCB only from .642 to .648.

\paragraph{OOF sensitivity analysis}
We combine evaluator scores with
$M_3$ predictions using the fixed rule in Section~\ref{sec:design}. With ICT-Eval, AUROC increases by
.035 (95\% CI $[.019,.050]$). Pairwise and top-1 accuracy each change by
.001 (CIs $[-.006,.007]$ and $[-.002,.005]$, respectively).

\paragraph{Selection without execution status}
To examine whether the pattern depends on execution status,
we repeat the comparison without it. When we add the ICT-Eval ensemble
to $M_2$, which uses only generator and benchmark identity, AUROC rises
by .128 on the fixed test set (95\% CI $[.087,.171]$) and .027 on LCB
($[.010,.045]$). Top-1 accuracy rises by .012 on the fixed test set
($[.000,.032]$) and falls by .007 on LCB ($[-.013,-.002]$, adjusted
$p=.080$). The LCB interval excludes zero, but the adjusted $p$-value
exceeds .05 because the correction accounts for multiple comparisons.
Even without execution status, the gains in discrimination do not consistently
improve selection.

\paragraph{Candidates without recorded crashes} The preceding comparison
removes execution status but retains all candidates. We now keep $M_3$
unchanged and restrict selection to candidates with no recorded crash
(NC). Here, adding the ICT-Eval ensemble improves AUROC by .073 on the
fixed test set and .029 on LCB (CIs $[.033,.114]$, $[.014,.043]$), but
pairwise accuracy changes by $-.004$ in both (CIs $[-.014,0]$). Top-1
accuracy is unchanged on the fixed test set and decreases by .002 on
LCB. On the NC+EP subset, AUROC gains remain inconclusive (CIs
$[-.009,.166]$ and $[-.025,.102]$); only 13 and 11 mixed-label tasks
remain. We apply the same fitted models to these subsets without
retraining.

\paragraph{Training for within-task ranking}
On the fixed test set, adding one score increased top-1 accuracy in
13 of 47 configurations for $G$, 16 for $P_1$ and eight for $P_2$.
On LCB none of the 42 scores improved top-1 accuracy over any of these
three baselines. No top-1 gain survived the separate exploratory BH
correction. Pairwise fitting sometimes reduced losses. On LCB, $P_1$
with a score exceeded $G$ with the same score in 32 of 42 top-1
comparisons, including 18 significant gains.
\begin{rqanswer}
\textbf{Answer to RQ3:} Adding evaluator scores to $M_3$ frequently
improves discrimination. Top-1 accuracy increases in 12 of 47
fixed-test configurations and in none of the 42 on LCB, where the
largest possible gain is .007. No top-1 gain remains significant
after correction. We therefore find no consistent support for
$H_1'''$.
\end{rqanswer}

\section{Discussion}
\label{sec:discussion}

\subsection{When Do Learned Evaluators Improve Selection?}
The combined rule was particularly competitive when one generator
consistently outperformed the others. On LCB, only five of R1's
220 failures had a correct alternative. Removing R1 changed the
decision. The trace-conditioned R1 Vanilla judge then improved on
the combined rule for Qwen and Llama. However, the same judge achieved lower top-1
accuracy than the combined rule in both five-fold
cross-validation and the fixed test set. The generator success rate cannot distinguish candidates from the same
generator~\cite{On-LLMs-Internal-Representation}. So whether giving judges
generator success rates improves their choices remains open.

\subsection{Why Can Better Predictions Leave Selection Unchanged?}

A score can distinguish easy tasks from difficult ones while leaving
the order of candidates for each task
unchanged~\cite{Which-Signals-of-Code-Correctness-Survive-Distribution-Shift}.
Comparing implementations of the same specification holds task
difficulty constant. It tests whether an evaluator can rank a correct
candidate above one that runs but gives a wrong answer. Among candidates
that passed all exposed tests without a recorded crash, ICT-Eval
ranked pairs more accurately than $M_3$, yet both selected a correct
candidate about as often. Few tasks in this subset had both outcomes. In our study, RQ2 compares different sets of configurations. RQ3 holds the baseline
fixed to isolate how adding a score changes its choices.

\subsection{How Much Improvement Was Possible?}
On LiveCodeBench, even a perfect selector could improve on $M_3$
by only four correct selections out of 611. On the fixed test set,
the oracle achieved .827 top-1 accuracy, compared with .741 for $M_3$.
Despite this 8.6 percentage-point gap, adding ICT-Eval for seed 44
raised AUROC by .054 without improving a single task's selection credit.

\subsection{Practical Recommendations}
Use the crash detector when execution status is available. If the
generators have solved other labeled tasks, estimate their success
rates on those tasks and test the combined rule. Give methods access
to the same tests when studying the value of traces.

Report both top-1 accuracy and the fraction of tasks with a correct
candidate. If both are low and close together, improving generation
may help more than reranking. When adding a score, count how often
the top choice changes and whether those changes help or hurt.

\section{Related Work}\label{sec:related}

\subsection{Reference-based Evaluation of Generated Code}
Similarity to a reference solution can be measured using text
overlap~\cite{BLEU,ROUGE,Meteor}, code-specific
metrics~\cite{codebleu,ruby}, execution traces~\cite{TraceSim} or syntax
trees~\cite{AST-Sim}. Different implementations can nevertheless exhibit
identical behavior~\cite{Out-of-the-BLEU}.

Pass@$k$ measures how often at least one of $k$ candidates passes
all tests~\cite{passk}. Additional tests can reveal missed
errors~\cite{HumanEvalPlus}. We ask whether a selector can identify
a correct candidate without seeing expected outputs.

 \subsection{Reference-free Correctness Prediction}

\emph{Self-consistency.}
IdentityChain~\cite{IdentityChain}, the Question
Neighbourhood~\cite{Question-Neighbourhood}, and
structural entropy~\cite{Structural-Entropy}
exploit consistency across model outputs as a proxy
for correctness without requiring reference
implementations.

\emph{LLM judges.} ICE-Score~\cite{ice-score} uses instruction-based
evaluation, while CodeJudge~\cite{codejudge} requests reasoning before a
verdict. LLM judging incurs computational costs and may introduce
biases~\cite{survey-on-LLM-as-a-judge,Judging-LLM-as-a-judge-with-MT-bench}.
In code evaluation, MARCH~\cite{march} frequently returned ties when
the evidence failed to distinguish candidates~\cite{aly2026when}.
The TopDown method (TDM)~\cite{Feedback-Driven} compares outputs
predicted from the specification with those inferred by tracing
the code without running it. We examine whether evidence from
actual executions helps LLM judges select a correct candidate.

\emph{Learned evaluators.} Code-DiTing~\cite{Code-DiTing} distills
reasoning into specialized evaluators. LEVER~\cite{LEVER} combines
execution-based verification with generation probabilities.
CodeRanker~\cite{Fault-Aware-Neural-Code-Rankers} and
RankEF~\cite{RankEF} use execution feedback during training. Other
approaches probe internal model
representations~\cite{openia,On-LLMs-Internal-Representation}. Because these learned
evaluators do not use execution traces at inference,
we developed ICT-Eval as an experimental instrument to study whether
intermediate program states help identify correct candidates.

\subsection{Correctness Prediction and Candidate Selection}

Ribeiro et al.~\cite{On-LLMs-Internal-Representation} rank candidates from
one generator. Motivated by the performance of observed success rates in
confidence assessment~\cite{Calibration-and-Correctness-LLM}, we examine
whether gains over crash detection persist when generator identity can
distinguish candidates. Campos et
al.~\cite{Which-Signals-of-Code-Correctness-Survive-Distribution-Shift}
report that execution-free predictors can discriminate well across
candidates yet rank them poorly within tasks. We examine both static
and execution-aware methods and measure how often the first choice is
correct. Whereas multicalibration combines generator confidence with
other features to improve
calibration~\cite{Multicalibration-for-LLM-based-Code-Generation}, we
ask whether adding an evaluator score improves selection beyond
generator identity, benchmark identity, and execution status.

\section{Threats to Validity}
\label{sec:threats}

\paragraph{Construct validity}
Because our correctness labels depend on test coverage and the
execution environment, candidates that pass the full suite may
still fail on unseen inputs. The suite includes the exposed tests,
some of which use private LCB inputs.

\paragraph{Internal validity}
On LCB, the crash detector covered all exposed tests, while the
six-trace limit left some tests out of judge prompts on 533 tasks.
Input limits truncated 95.7\% of ICT-Eval trace
representations and 90.1\% of LEVER inputs.
To address this limitation in ICT-Eval, we
introduced the AllExposed variant, which
summarizes every exposed test. Nevertheless,
the combined rule achieved higher top-1 accuracy
than both AllExposed and all static judges. Even without execution status
in the baseline, better discrimination did not consistently improve
selection. Methods differed in inputs and capacity. On LCB, correctness labeling and crash detection
may share execution results, although they assess
different outcomes.

\paragraph{External validity}
With one candidate from each of three generators per task, we
could only assess selection across generators. All four benchmarks
use Python, and only LCB was excluded from fitting. Our findings
may therefore differ for other generator pools, benchmarks or
languages.

\paragraph{Conclusion validity}
Our confidence intervals reflect variation across tasks with
candidates and evaluators held fixed. Because configurations
share models, prompts and tasks, their results may be correlated.
The small fixed test set limits precision. Pairwise accuracy is
also less precise in NC+EP because few tasks retain both correct
and incorrect candidates. We therefore
cannot infer equivalent performance from a nonsignificant difference.

\section{Conclusion}
\label{sec:conclusion}

In our study, several learned evaluators and LLM judges outperformed crash
detection alone. In five-fold cross-validation, none exceeded
the 74.8\% top-1 accuracy of the combined rule, which uses execution
status and generator success rates. The choice of generators mattered.
When only Qwen and Llama competed on LiveCodeBench, one judge
significantly outperformed the combined rule.

Among standalone methods, better discrimination generally
accompanied better selection. Adding evaluator scores to a predictor
that already used generator identity, benchmark identity and execution
status often improved discrimination but rarely changed the choice
for the better. We recommend evaluating selectors on the intended generator pool
and reporting how often a new score corrects a selection error or
introduces one.

Future work should examine candidates from the same generator or
from generators with similar success rates. Comparing outputs
alone with outputs and intermediate program states under the same
test and input budgets could reveal when traces help identify
incorrect candidates.

\bibliographystyle{IEEEtran}
\bibliography{refs}
\end{document}